\documentclass[sigconf]{acmart}
\usepackage{amsmath,amssymb}
\usepackage{unicode-math}
\usepackage{float}
\copyrightyear{2027}
\acmYear{2027}
\setcopyright{cc}
\setcctype{by}
\acmConference[WSDM Companion '27]{Companion of the Twentieth ACM International Conference on Web Search and Data Mining}{February 15--19, 2027}{Hong Kong, China.}
\acmBooktitle{Companion of the Twentieth ACM International Conference on Web Search and Data Mining (WSDM Companion '27), February 15--19, 2027, Hong Kong, China}
\acmISBN{979-8-4007-3118-1/2027/02}
\acmDOI{10.1145/3862323.3877357}
\makeatletter
\def\@authorfont{\normalsize\sffamily}
\def\@affiliationfont{\fontsize{5.0}{6.1}\selectfont\normalfont}
\patchcmd{\@mkauthors@iii}{\and\par\bigskip}{\and\par\vspace{0pt}}{}{}
\patchcmd{\@mkbibcitation}{\par\nobreak}{\par\nobreak\interlinepenalty=10000\relax}{}{}
\patchcmd{\@titlenotes}{\footnotetext[1]{Corresponding author}}{}{}{}
\newcommand\secondcorrespondingauthor{%
  \g@addto@macro\addresses{\@secondcorrmark}%
}
\def\@secondcorrmark{\g@addto@macro\@currentauthors{%
  \advance\hfuzz by 5pt\relax\textsuperscript{*}\relax}%
}
\makeatother
\newcommand{\bl}[1]{\textbf{#1}}
\newcommand{\Rq}{\mathbb{R}}
\renewcommand{\arraystretch}{0.94}
\title{CMR: Content-Anchored Selective Memory Retrieval
for Long-Sequence Recommendation}

\author{Pinbo Wang}
\affiliation{%
  \institution{Zhejiang University of Technology}
  \city{Hangzhou}
  \country{China}
}
\email{Wpb200708@outlook.com}

\author{Zhijie Lai}
\affiliation{%
  \institution{Zhejiang University of Technology}
  \city{Hangzhou}
  \country{China}
}
\email{kriyalai@yeah.net}

\author{Yimei Zhang}
\secondcorrespondingauthor
\affiliation{%
  \institution{Zhejiang University of Technology}
  \city{Hangzhou}
  \country{China}
}
\email{yimeizhang0229@zjut.edu.cn}

\author{Ruiji Xu}
\affiliation{%
  \institution{Zhejiang University of Technology}
  \institution{Zhejiang Key Laboratory of Visual Information Intelligent Processing}
  \city{Hangzhou}
  \country{China}
}
\email{xrj@zjut.edu.cn}

\author{Linan Zhu}
\affiliation{%
  \institution{Zhejiang University of Technology}
  \institution{Zhejiang Key Laboratory of Visual Information Intelligent Processing}
  \city{Hangzhou}
  \country{China}
}
\email{zln@zjut.edu.cn}

\author{Zhi Liu}
\affiliation{%
  \institution{Zhejiang University of Technology}
  \institution{Zhejiang Key Laboratory of Visual Information Intelligent Processing}
  \city{Hangzhou}
  \country{China}
}
\email{lzhi@zjut.edu.cn}

\author{Guojiang Shen}
\affiliation{%
  \institution{Zhejiang University of Technology}
  \institution{Zhejiang Key Laboratory of Visual Information Intelligent Processing}
  \city{Hangzhou}
  \country{China}
}
\email{gjhshen1975@zjut.edu.cn}

\author{Xiangjie Kong}
\affiliation{%
  \institution{Zhejiang University of Technology}
  \institution{Zhejiang Key Laboratory of Visual Information Intelligent Processing}
  \city{Hangzhou}
  \country{China}
}
\email{xjkong@ieee.org}

\author{Xiao Han}
\correspondingauthor
\affiliation{%
  \institution{Zhejiang University of Technology}
  \institution{Zhejiang Key Laboratory of Visual Information Intelligent Processing}
  \city{Hangzhou}
  \country{China}
}
\email{hahahenha@gmail.com}

\renewcommand{\shortauthors}{Pinbo Wang et al.}
\begin{document}

\begin{abstract}
Long interaction histories are cheap to store and expensive to read. A
user's record may hold thousands of entries, most of which bear on
none of the next clicks, and every identifier in it is tied to the
catalog that issued it. We study next-item prediction
under a limited readout budget. The reader must read cheaply,
keeping only $B$ earlier entries in memory, and the rule it learns
for reading them must carry over to a new catalog, where only the
offline keys are rebuilt. No current recommender meets both demands,
so gains from longer histories stay unattributable and retrieval does
not survive a catalog change.
We propose Content-Anchored Selective Memory Retrieval (CMR), a method for sequential recommendation that organizes the readout
over a fixed budget as a controlled comparison and anchors the most
selective readout on content keys that are frozen and built offline
from interaction data. The controlled comparison
makes the gain attributable to reading or to selection, the frozen
keys make a catalog change cost only their rebuilding, and the
content anchoring keeps the readout stable where learned identifier
keys degenerate. On the Amazon Books and
Yelp18 check-in datasets, CMR outperforms all baselines, and the
code is available at \url{https://github.com/wpb2007/CMR}.
\end{abstract}



\maketitle

\section{Introduction}

Search is moving from engines to agents, and the histories behind
those searches now stretch over long horizons. Sequential
recommendation turns such a history into the next item; earlier
work encoded it with recurrent
networks~\cite{hidasi2016grun}, and its standard form
is now the self-attention sequence model~\cite{vaswani2017attention}.
At every step, the model reads a prefix of the record, so
prediction cost is set by how much of that record the attention may
touch. A user's record can hold several thousand entries, and the
self-attention cost of modeling all of them grows quadratically with
sequence length. Serving systems therefore shorten the attention span and
hand the older part of the record to a cheaper path. Against this
setting, current methods fall into two lines.

\bl{Memory-free models} read the raw history directly and keep no reusable memory, so every prediction is computed only from the entries the model touches at that moment. Short-window
models~\cite{kang2018sasrec,sun2019bert4rec} restrict attention to
recent interactions, which limits access to long-term user preferences. Lifelong-behavior
retrieval~\cite{qi2020search} reads the record with a learned
retriever over the user's full history, and interest-routing
designs~\cite{li2019min,cen2020comirec} first carve the record into
coherent interest clusters and read each cluster with its own path.
Further approaches~\cite{tan2021sine,fan2022stosa,park2025tale} extend
historical modeling through sparse-interest modeling, stochastic
attention, and temporal or frequency-domain filtering; each reports a gain
over the window-only baseline. Yet in a long record the entries that bear on the current request are sparse. A wider window therefore spends its budget on the irrelevant majority, and the quadratic cost stays in place. Existing evaluations report one number, so a lift over the window-only baseline cannot be assigned to broader coverage or to selection. Uniform reading can post the same lift as selective
reading.

\bl{Memory-based models} maintain a bank of past experience and read
it back. This design has a long lineage. Early memory networks attend over a
stored set of slots~\cite{weston2015memnn}, and end-to-end variants
stack those slots so that a read can traverse several
hops~\cite{sukhbaatar2015e2e}. Memory-augmented recommenders incorporate
memory mechanisms into sequential recommendation~\cite{ma2020magnn} and
contrastive representation learning~\cite{xie2022cl4srec} to retain and
reuse historical user information. At prediction time the
readout addresses the bank through a learned key space, so months-old
interactions stay available as evidence rather than being discarded.
Their limit is on the keys. Every design above addresses its bank
through item identifiers or through embeddings fitted on one corpus.
When the catalog changes, the new items have no keys, and the bank sits
unread until the retriever is retrained.

The two lines leave two open requirements. The first is measurement, and the
readout has to be laid out as a controlled comparison under a fixed
budget, with a uniform strategy
that reads the same bank without selecting as the reference for the
value of selection, and a none setting that skips the bank as the
reference for the value of reading. Without both controls, a gain
over the window-only model cannot be assigned to either effect, and
a design that adds capacity and selection at once cannot tell which
produced the lift. Transfer is the other requirement: the selective readout has to run on keys that survive a catalog change. Keys built offline from
interaction data and frozen before training satisfy this, because a
new catalog replaces the keys and leaves the projection and the gate
untouched. A reader that satisfies both rebuilds only its keys for a
new catalog, and the query projection and the gate carry over. The
next section fixes the terms and the budget that make these two
requirements measurable.

To address these limitations, we propose \bl{Content-Anchored Selective Memory Retrieval} (CMR), a method for sequential recommendation that makes the gain attributable by scoring the
selective read against a read of the same bank without selection,
and that transfers across catalogs by running retrieval on content
keys rebuilt offline from interaction data. In a long-history
recommender, the
readout must stay cheap at serving time, keep the older entries a
request depends on within reach, and survive a catalog change that
renames every item. CMR puts that readout under
two budgets. Only the most
recent $R$ interactions enter attention, compressed into a query by
the window encoder; up to $B$ earlier interactions wait in a memory
bank that the readout condenses into a single memory vector, and a
learnable gate decides how much of the vector enters the scoring, so
$R$ bounds what the attention sees and $B$ bounds how far back the
readout can reach. The selective read is scored against a read of
the same bank without selection, so the gain separates into the part
that comes from reading the older entries and the part that comes
from choosing among them. A catalog change rebuilds only the
offline content keys; the reading rule carries over at zero in-domain
parameters. Because the keys are content rather than identifiers,
the readout stays selective where learned identifier keys degenerate,
and Section~4.6 shows it directly. A learned similarity base runs
to a near-uniform readout on Books, and only the frozen content
keys keep the selection intact. Our contributions are as follows:
\begin{itemize}
\item CMR organizes long-history readout under two budgets, $R$ for
attention and $B$ for the memory bank, as a controlled comparison
that separates the gain from reading the older entries from the
gain from choosing among them.
\item The selective branch is anchored on content keys built offline
and frozen before training; a catalog change rebuilds only the
keys, and the reading rule carries over at zero in-domain
parameters.
\item On Amazon Books and the Yelp18 check-in dataset, CMR
outperforms eight baselines under full-vocabulary ranking, and all
sixty-four pairwise comparisons remain significant after Holm
step-down correction.
\end{itemize}

\section{Preliminaries}

\noindent \bl{Interaction history.} A user (or agent) produces a
time-ordered history $H=(h_1,h_2,\ldots,h_n)$, where $h_t$ is the item
identifier of the $t$-th interaction and $n$ can reach several
thousand. We abbreviate the two catalogs as Books for Amazon Books and
Check-ins for the Yelp18 check-in data. Identifiers are offset by $+1$
and identifier $0$ is reserved for padding. The task is to predict the
item $i_*$ of the next interaction.

\noindent \bl{Evaluation protocol.} To keep training, selection, and
scoring apart, both datasets follow the user-level leave-consecutive-feedback (LCF) protocol. The model receives the training history and predicts the first item of a held-out sequence, so the
validation and test sets stay disjoint.

\noindent \bl{Readout budget and split.} We split $H$ into two disjoint segments. The window is what attention reads, and
the bank is what the readout reads. Let $r=\min(R,n)$. The most recent $r$ entries
form the context window $H^{c}=(h_{n-r+1},\ldots,h_n)$, fed into the
window encoder; when the history holds at least $R+B$ entries, the
preceding $B$ form the memory bank
$H^{m}=(h_{n-R-B+1},\ldots,h_{n-R})$, and a shorter history uses
whatever precedes the window. $R$ is the window length and $B$ the bank
capacity; the model observes up to $R{+}B$ entries, at most $R$ of
which enter attention.

\noindent \bl{Problem definition.} Given $(H^{c},H^{m})$ and a
candidate item $i$, we write the next-item problem as
$i^{*}\in\arg\max_{i}\,\mathrm{score}(i \mid H^{c}, H^{m})$, the
objective every design choice below serves.

\section{Method}

\begin{figure*}[t]
\centering
\includegraphics[width=0.73\textwidth]{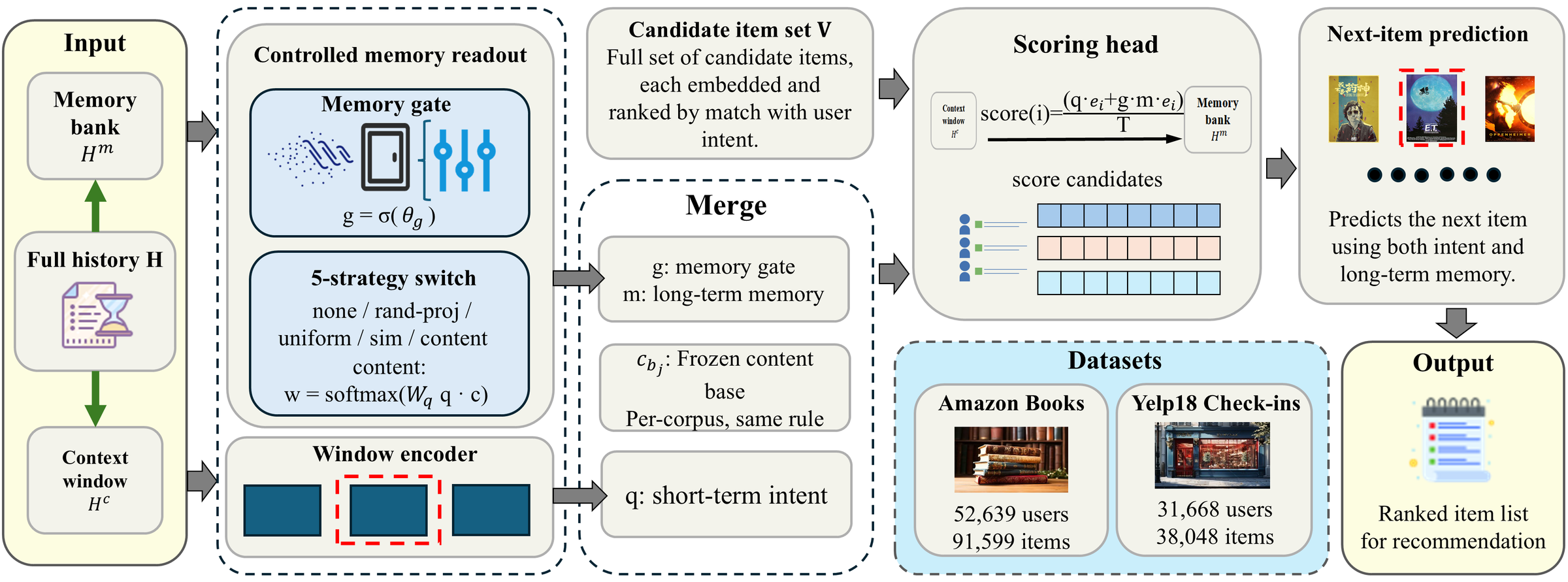}\caption{The overview of CMR. The three content variants in the experiments instantiate the content branch (i2i/i2v) and its random-projection control (content-rand).}
\Description{Architecture diagram of CMR. The full history splits
into a recent context window and an earlier memory bank; the window
encoder produces a query, the controlled readout condenses the bank
under five strategies, and a gated scoring head fuses both to rank
candidate items.}
\end{figure*}

\subsection{Framework overview}

CMR has two modules (Figure~1). A controlled memory readout treats how to read
the bank as the independent variable; a content-anchored retrieval
pins the most selective readout on a frozen content base built per
corpus by the same rule. The two share the query and the scoring head. When a new catalog is adopted, its content keys are rebuilt, the query
projection and the gate stay in place, and the window encoder is
re-fitted.

\subsection{Controlled readout strategies}

The bank holds the user's earlier interactions; reading all of them
with equal weight is noisy and the window alone discards long-term
preference, so the readout is selective. We place a weight
distribution $\mathbf{w} \in \Rq^{B}$ over the valid entries
($\sum_j w_j = 1$, padding slots $w_j{=}0$) and compress it into one
vector:
\begin{equation}
\mathbf{m} = \sum_{j=1}^{B} w_j\, \mathbf{e}_{b_j},
\end{equation}
where $H^{m}=(b_1,\ldots,b_B)$ are the memory bank entries and
$\mathbf{e}_{b_j} \in \Rq^{d}$ are the corresponding item
embeddings, $d{=}128$.

The strategies differ only in the rule for $\mathbf{w}$. The uniform strategy sets $w_j = 1/|H^{m}|$, which reads the whole bank
without selecting and is the reference against which every other rule is
judged. The similarity strategy (sim) uses the learned item embeddings
as keys and weights entries by the match with the query,
$w_j \propto \exp\big(\langle \mathbf{q}, \mathbf{e}_{b_j}
\rangle \big/ \tau\big)$, where $\mathbf{q}$ is the hidden state of
the last valid position and $\tau{=}\exp(\theta_\tau){>}0$ a learnable
temperature. The content strategy swaps in frozen content keys
$\mathbf{c}_{b_j}$ under the same softmax form, described next. The
window-only baseline (none) sets $\mathbf{m} \equiv \mathbf{0}$.

These rules anchor a two-part comparison. With $M_{*}$ the test
HR@10 under rule $*$, the information gain
$\Delta_{\mathrm{info}} = M_{\mathrm{uniform}} - M_{\mathrm{none}}$
measures what reading the bank is worth, since the two differ only in
whether the bank is read; the selectivity gain
$\Delta_{\mathrm{sel}} = M_{\mathrm{content}} - M_{\mathrm{uniform}}$
measures what weighting is worth, since the two read the same entries
under different weights.

\subsection{Content-anchored retrieval and scoring}

Content is the only rule whose keys must survive a catalog change,
since a new catalog re-identifies every item. The retrieval side
therefore runs on keys that do not depend on the item vocabulary. The keys are
frozen content representations $\mathbf{c}_{b_j} \in \Rq^{c}$, with
$c{=}128$, built offline; the query enters this space through a learned
map $\mathbf{W}_q \in \Rq^{c \times d}$, the only learned map of
the retrieval rule, and
\begin{equation}
w_j \propto \exp\!\Big( \langle \mathbf{W}_q \mathbf{q},\,
\mathbf{c}_{b_j} \rangle \big/ \tau_c \Big),
\end{equation}
where $\tau_c$ is a learnable temperature, and a deterministic
random-projection base keeps the rule in place; it
removes only the interaction structure behind the keys. The keys
carry no trainable in-domain parameter, so the gain cannot come from a
key space refitted to the evaluation catalog.

The window $H^{c}$ passes through item embeddings
$\mathbf{e}_i \in \Rq^{d}$ and positional encoding into a two-layer
causal Transformer (2 heads, FFN width 256); the hidden state of the
last valid position is the query $\mathbf{q}$. The scoring head fuses
the two sources with a learned gate:
\begin{equation}
\mathrm{score}(i) = \frac{\mathbf{q} \cdot \mathbf{e}_i + g\,
\mathbf{m} \cdot \mathbf{e}_i}{T},
\end{equation}
where $\mathbf{q} \cdot \mathbf{e}_i$ matches window intent to item
$i$, $\mathbf{m} \cdot \mathbf{e}_i$ is the memory add-on,
$g{=}\sigma(\theta_g) \in (0,1)$ is the memory gate, fixed to zero
under none so the model reduces to window-only prediction, and $T$
is the loss temperature. We train with cross-entropy over the full
vocabulary $\mathcal{V}$:
\begin{equation}
\mathcal{L} = -\log \frac{\exp(\mathrm{score}(i_*))}{\sum_{i
\in \mathcal{V}} \exp(\mathrm{score}(i))}.
\end{equation}

\section{Experiments}

\begin{table*}[!t]
\centering
\caption{Main results. HR@5, HR@10, NDCG@10, and MRR@10 against the
baselines. The underlined value is the strongest baseline per column
(one representative where baselines tie), and Improve is CMR's
relative gain over it.}
\scriptsize
\setlength{\tabcolsep}{10pt}
\renewcommand{\arraystretch}{0.86}
\begin{tabular}{lcccccccc}
\toprule
& \multicolumn{4}{c}{Books} & \multicolumn{4}{c}{Check-ins} \\
\cmidrule(lr){2-5}\cmidrule(lr){6-9}
Method & HR@5 & HR@10 & NDCG@10 & MRR@10 & HR@5 & HR@10 & NDCG@10 & MRR@10 \\
\midrule
\bl{CMR (ours)} & \bl{0.0250} & \bl{0.0351} & \bl{0.0212} & \bl{0.0169}
& \bl{0.0104} & \bl{0.0190} & \bl{0.0086} & \bl{0.0054} \\
\midrule
SASRec~\cite{kang2018sasrec}
& \underline{0.0028} & 0.0052 & 0.0027 & \underline{0.0020}
& 0.0041 & 0.0074 & 0.0034 & \underline{0.0023} \\
BERT4Rec~\cite{sun2019bert4rec}
& 0.0028 & 0.0052 & 0.0027 & 0.0020
& 0.0041 & 0.0074 & 0.0034 & 0.0023 \\
SRGNN~\cite{wu2019srgnn}
& 0.0023 & 0.0048 & 0.0020 & 0.0012
& 0.0032 & 0.0063 & 0.0029 & 0.0019 \\
SimGCL~\cite{yu2022simgcl}
& 0.0028 & 0.0051 & 0.0023 & 0.0015
& 0.0043 & 0.0073 & 0.0034 & 0.0023 \\
Linear pool~\cite{park2025tale}
& 0.0018 & \underline{0.0114} & \underline{0.0038} & 0.0017
& 0.0005 & 0.0058 & 0.0018 & 0.0007 \\
Inp.-aug~\cite{xie2022cl4srec}
& 0.0025 & 0.0047 & 0.0022 & 0.0014
& 0.0042 & 0.0074 & \underline{0.0035} & 0.0023 \\
SINE-style~\cite{tan2021sine}
& 0.0028 & 0.0053 & 0.0025 & 0.0016
& \underline{0.0044} & \underline{0.0076} & 0.0034 & 0.0022 \\
STOSA-style~\cite{fan2022stosa}
& 0.0020 & 0.0044 & 0.0018 & 0.0011
& 0.0040 & 0.0071 & 0.0033 & 0.0022 \\
\midrule
Improve & +793\% & +208\% & +458\% & +745\%
& +136\% & +150\% & +146\% & +135\% \\
\bottomrule
\end{tabular}
\end{table*}

\subsection{Datasets}

Amazon Books (2014) holds 52,639 users and 91,599 items; the Yelp18
check-in data holds 31,668 users and 38,048 items. Both follow the user-level LCF protocol. Each history is sliced into consecutive
training, validation, and test prefixes, so no interaction crosses a
split, with 405,904 / 26,320 / 26,319 samples for Books and
243,841 / 15,834 / 15,834 for Check-ins. Each user contributes up to
8 prefix instances, validation and test are split by user-index
parity, and model selection uses only the validation set. We report
HR@$k$ over the full vocabulary as the primary metric, not a sampled
candidate set, since sampling can reorder models~\cite{krichene2020sampled}.

\subsection{Baselines}

We compare against SASRec~\cite{kang2018sasrec} and
BERT4Rec~\cite{sun2019bert4rec} as classical sequential
recommenders, SRGNN~\cite{wu2019srgnn} and
SimGCL~\cite{yu2022simgcl} as graph-based recommenders,
SINE-style~\cite{tan2021sine} and
STOSA-style~\cite{fan2022stosa} as long-history recommenders in
simplified form, and two adapted variants, linear
pooling~\cite{park2025tale} and input
augmentation~\cite{xie2022cl4srec}. BERT4Rec is adapted to a
single-pass next-item scorer over the last position, where causal and
bidirectional attention coincide; the adapted model is structurally
equivalent to SASRec, and the two independently trained rows coincide
by construction~\cite{klenitskiy2023dross}.

\subsection{Experimental setup}

The main runs follow a 160-epoch protocol, P160, with $R=10$, $B=512$,
a gate logit initialized at 0.9, validation-driven early stopping, two
seeds per dataset trained from scratch, learning rate
$5{\times}10^{-4}$, loss temperature $T=0.2$, and batch size 1024.
The sweeps and ablations in Tables~3 and~4 use the Books full-history base, one
160-epoch i2i run with $R=10$, $B=256$, gate 0.9, and $T=0.3$; it
scores 0.0351, the bold reference level in both tables. All runs use
one NVIDIA GeForce RTX 5090 (32~GB), an Intel Core i9-9900K at 3.60~GHz with 62~GB of RAM, under Ubuntu 24.04.4 LTS, in
PyTorch 2.7.1.

The i2i and i2v bases are pre-computed offline from the training split
only, with only the item vocabulary shared across splits, and frozen
for the whole training; they are row-normalized, have row 0 zeroed,
and carry no in-domain parameters. i2i is a PPMI-normalized spectral
embedding of item co-occurrence in the spirit of word2vec-style
negative sampling~\cite{levy2014word}, built with a co-occurrence
window of 40 (full SVD up to 6,000 items, truncated beyond), and i2v
averages the input and output vectors of a skip-gram item2vec
model~\cite{barkan2016i2vec} with a context window of 5.

The two gains are additive by construction. We test whether both are
positive, i.e., whether the ordering
$\mathrm{content} > \mathrm{uniform} > \mathrm{none}$ holds, which
requires $\Delta_{\mathrm{sel}} > 0$ and $\Delta_{\mathrm{info}} > 0$.
The random-projection base sharpens the second term. It keeps the
retrieval rule and drops only the interaction structure, so its gap to
the content rule is the part of $\Delta_{\mathrm{sel}}$ that the
content signal supplies. The results below test this chain per
dataset.

\subsection{Statistical significance}

Per-sample differences between two
strategies are compared with a paired $t$-test and a Wilcoxon
signed-rank test over the test instances, $\alpha{=}0.05$. Against
the eight baselines in Table~1, CMR is significantly better in all
sixty-four cells of HR@5, HR@10, NDCG@10, and MRR@10. A Holm
step-down correction within each metric family leaves all sixty-four
cells significant.

\subsection{Main results}

\begin{table}[t]
\centering
\caption{Main protocol (P160), mean HR@10. The best-baseline column takes the
strongest Table~1 baseline in each domain (linear pooling on
Books, SINE-style on Check-ins).}
\scriptsize
\setlength{\tabcolsep}{5pt}
\renewcommand{\arraystretch}{0.86}
\begin{tabular}{lcccc}
\toprule
Domain & none & uniform & best baseline & content\,i2i \\
\midrule
Books     & 0.0044 & 0.0166 & 0.0114 & \bl{0.0331} \\
Check-ins & 0.0071 & 0.0082 & 0.0076 & \bl{0.0182} \\
\bottomrule
\end{tabular}
\end{table}

The results are shown in Table~1, where CMR achieves the strongest score in every metric column of both domains. Table~2 reports the controlled readout chain as two-seed means. On Amazon Books the i2i readout reaches HR@10 of 0.0331,
above the uniform readout at 0.0166 and the window-only baseline at
0.0044; the chain i2i $>$ uniform $>$ none holds for both seeds and
is significant in every comparison. On Check-ins it reaches 0.0182
and outperforms both controls consistently. Both CMR rows in Table~1
are single runs, the full-history run on Books and one P160 seed on
Check-ins.
The gain is not capacity. The lift over the uniform read of the same bank comes from the selectivity of the
retrieval rule itself, and the co-occurrence keys add the remainder
over a random projection, as the content study below isolates.
Figure~2 shows the five readout strategies in a 40-epoch focused run,
where i2i separates from every other strategy on Books.

\subsection{Content-anchored retrieval}

Both data-driven bases lift the readout over the uniform control, but
the lift is not all content. The random-projection base reaches 0.0280
on Books, far above the uniform 0.0163, so much of the benefit of a
retrieval path comes from having a parameterized reader; the
co-occurrence keys add the rest and reach 0.0351. In the temperature
study (Figure~3) the content temperature $\tau_c$ settles near 0.13 on
Books and between 0.125 and 0.128 on Check-ins, and the sim
temperature diverges to about 1,267 on Books; there the softmax over
keys is nearly flat, the weights approach a uniform average, and the
readout loses its selectivity. The gate behaves similarly. It converges between 0.50 and 0.73 and stays at zero under none, so
memory enters at partial strength.

\begin{figure}[t]
\centering
\includegraphics[width=0.68\columnwidth]{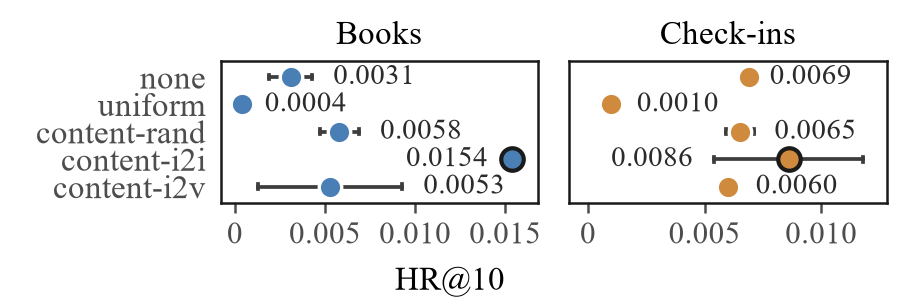}
\caption{Five readout strategies in the 40-epoch focused run
($R{=}10$, $B{=}512$, $T{=}0.2$, three seeds), HR@10 with one
standard deviation. On Books content-i2i reaches 0.0154, far above
every other strategy, and content-i2v runs near the content-rand
level with one seed near zero; on Check-ins the strategies sit close
together.}
\Description{Dot plot of HR@10 for five readout strategies (none,
uniform, content-rand, content-i2i, content-i2v) on Books and
Check-ins, with error bars of one standard deviation. On Books,
content-i2i reaches 0.0154 and separates from every other strategy,
and content-i2v sits near the content-rand level; on Check-ins the
strategies sit close together.}
\end{figure}
\begin{figure}[t]
\centering
\includegraphics[width=0.68\columnwidth]{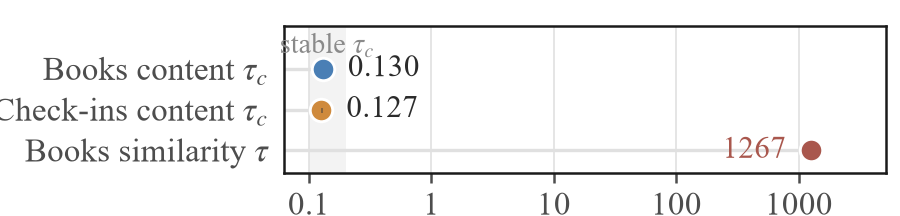}
\caption{Converged temperature on a log scale.}
\Description{Log-scale dot plot of converged temperatures. The
content temperature settles near 0.13 on both domains, and the Books
similarity temperature diverges to about 1267.}
\end{figure}

\subsection{Parameter study}

Across three trials on Books, i2i outperforms the
random-projection base, and on Check-ins i2i and i2v both surpass the
uniform baseline; one i2v seed collapses on Books, so i2i is the
primary downstream base.

\begin{table}[t]
\centering
\caption{Single-factor parameter scans.}
\scriptsize
\setlength{\tabcolsep}{3pt}
\renewcommand{\arraystretch}{0.86}
\begin{tabular}{lcc}
\toprule
Factor & Values & Books \\
\midrule
Epochs & 40 / 80 / 160 & 0.0148 / 0.0283 / \bl{0.0351} \\
Memory size $B$ & 64 / 128 / 256 / 512 & 0.0311 / 0.0344 / \bl{0.0351} / 0.0327 \\
Context window $R$ & 10 / 20 / 50 & \bl{0.0351} / 0.0292 / 0.0308 \\
Gate init $\theta_g$ & 0.0 / 0.9 / 1.3 & 0.0335 / \bl{0.0351} / 0.0335 \\
Loss temperature $T$ & 0.1 / 0.2 / 0.3 & 0.0288 / 0.0322 / \bl{0.0351} \\
Depth & 2 / 4 layers & \bl{0.0351} / 0.0331 \\
Dropout & 0.1 / 0.3 & \bl{0.0351} / 0.0294 \\
Gate structure & scalar / per-item & \bl{0.0351} / 0.0126 \\
\bottomrule
\end{tabular}
\end{table}

Table~3 varies one factor at a time on the Books full-history base, and all
eight rows move the score. Training budget dominates, 40 and 80
epochs reaching 0.0148 and 0.0283 against 0.0351 at 160, and the
capacity rows peak at the adopted base levels $B{=}256$ and $R{=}10$.
Gate initialization is flat around $\theta_g{=}0.9$, the loss temperature
settles at 0.3, and the only large drop outside capacity is
per-item gating, 0.0126.

\begin{table}[H]
\centering
\caption{Ablation study.}
\scriptsize
\setlength{\tabcolsep}{10pt}
\renewcommand{\arraystretch}{0.86}
\begin{tabular}{lc}
\toprule
Configuration & Books \\
\midrule
Full model & \bl{0.0351} \\
Gate fixed 0.5 & 0.0332 \\
Hard memory weight (one-hot) & 0.0328 \\
No projection & 0.0317 \\
Frozen retrieval $\tau_c$ & 0.0338 \\
Random-projection base & 0.0280 \\
Uniform retrieval & 0.0163 \\
No memory & 0.0050 \\
\bottomrule
\end{tabular}
\end{table}

\subsection{Ablation experiments}

Table~4 removes one component at a time from the full model at
0.0351, and every removal lowers the score. Fixing the gate to 0.5, using a hard one-hot assignment instead of soft weights, and freezing the retrieval temperature each cost moderate drops. Removing the query projection costs nearly 10\%. Swapping in the random projection drops more than 20\%. Removing memory leaves 0.0050, an 86\% drop. The last two say the retrieval rule and its content keys each
carry a real share. The 0.0044 none level of Table~2 is a P160 mean
and the 0.0050 here is the single full-history run, so the two differ by protocol. The uniform pair differs the same way (0.0166 in Table~2,
0.0163 here). Fitting i2v bases to the first and second halves of the
histories tells the same story. On Check-ins the first-half basis matches the full-history one and the recent-half basis drops nearly
40\%, so the period that supplies the keys matters.

\section{Related work}

Long-history recommendation has been approached from two
directions, and each leaves one of the two requirements of Section~1
open. Short-window models encode a fixed span of recent
interactions~\cite{kang2018sasrec,sun2019bert4rec}. Reading further has so far changed the mechanism rather than the
measurement. SINE, STOSA, and TALE activate sparse slots, sample an
attention span, and pool over time~\cite{tan2021sine,fan2022stosa,park2025tale}. Closest to
our setting are the memory-augmented models, which read a stored set
of slots with attention~\cite{weston2015memnn} or keep past
experience for reuse~\cite{xie2022cl4srec}. Their lookup runs on item
identifiers or on embeddings fitted to one catalog, so a new catalog
invalidates the keys. Drift-adaptive job
recommendation~\cite{han2024jobdrift} and dispatch-oriented fleet
optimization~\cite{han2025garlic,han2027mobivave} face the same key
problem in their own domains. CMR meets both requirements at once. It keeps the bank capacity
fixed, prices reading against a uniform read of the same bank, and
anchors selection on content keys computed offline and frozen, so a catalog change replaces the keys and leaves the
projection and the gate in place.

\section{Conclusion}

In this work, we propose CMR, a content-anchored selective memory
retrieval method for next-item prediction over long histories under a
fixed readout budget. It addresses two challenges of long-history recommendation,
making the gain of reading attributable and keeping retrieval
valid after a catalog change. To this end, CMR reads the
memory bank as a controlled comparison and anchors the selective read on
content keys built offline and frozen. Experimental results show that CMR
ranks first in HR@5, HR@10, NDCG@10, and MRR@10 against every baseline
on Amazon Books and the Yelp18 check-in data.

\section*{Acknowledgments}
This work was supported by the Zhejiang Provincial Natural Science
Foundation of China under Grant No. LQN26F030027.

\end{document}